# From Multiband Fermiology to Radiation Shielding: A Comprehensive Computational Investigation of $βPd_5$ (β = Ba, Ca, Sr) Kagome Compounds

Tanvir Khan[1, 2], J. H. Abir[1], M.R.U.S. Shapon[1], Razia Marzia[1, 2], S. H. Naqib[1]*

[1]Department of Physics, University of Rajshahi, Rajshahi 6205, Bangladesh
[2]Advanced Materials Research Laboratory for Energy Storage Capacity Enhancement, Department of Physics, Chittagong University of Engineering & Technology, Chattogram-4349, Bangladesh
*Corresponding author email: jsr_eda1@ru.ac.bd (S. H. Naqib)

## Abstract

Kagome materials offer a distinctive platform for investigating unconventional electronic structures and their influence on functional properties. Herein, first-principles calculations are employed to systematically explore the structural, mechanical, electronic, optical, vibrational, thermophysical, and radiation-shielding properties of $βPd_5$ (β = Ca, Sr, Ba). All three compounds crystallize in the hexagonal $CaCu_5$-type structure (space group P6/mmm) and exhibit mechanical and dynamical stability. Their electronic structures reveal a multiband metallic character dominated by Pd-derived electronic states, featuring nearly flat bands, van Hove singularities, Dirac-like crossings, and multiple Fermi-surface sheets. Spin-orbit coupling induces moderate modifications in the band dispersion without altering their metallic nature. The optical response exhibits pronounced anisotropy, strong low-energy reflectivity, broad absorption, and distinct plasmon-loss features. Phonon and thermophysical analyses reveal progressive lattice softening from $CaPd_5$ to $BaPd_5$, accompanied by a reduction in Debye temperature from 307.69 to 256.82 K and low lattice thermal conductivity. Notably, $BaPd_5$ exhibits comparatively superior photon attenuation, characterized by higher mass attenuation coefficients and lower half-value layers and mean free paths. These findings provide insight into the interplay between Kagome-derived electronic states and the multifunctional physical properties of Pd-based Kagome compounds.

## 1 Introduction

Kagome materials have attracted considerable attention in condensed-matter and materials physics because of their characteristic lattice formed by corner-sharing triangles arranged within a hexagonal framework [1–3]. This geometrically frustrated arrangement strongly influences the motion of electrons and lattice vibrations and may generate physical features that are uncommon in conventional crystalline materials. Consequently, a large variety of Kagome compounds have been theoretically predicted and experimentally realized with different chemical compositions, structural dimensionalities, and electronic ground states [4–6]. The close relationship between lattice geometry and the resulting electronic, mechanical, optical, and thermal responses makes

Kagome systems attractive not only for fundamental studies but also for exploring multifunctional materials with potential technological applications.

A wide range of structural families containing Kagome-like networks has already been reported. Typical examples include the (11)-type CoSn and FeSn systems [7–11], boron-containing $MB_3$ compounds [12–14], $MB_6$-based structures [15,16], $Mn_3X$ breathing-Kagome compounds [17,18], trimerized $Nb_3X_8$ systems [19,20], and the widely investigated $AV_3Sb_5$ family [21–27]. Kagome arrangements are also found in $YT_6Sn_6$, $AV_6Sb_6$, $Co_3Sn_2S_2$, FeGe, $RV_6Sn_6$, $YMn_6Sn_6$, and several other transition-metal-based compounds [28–37]. These materials exhibit a broad range of electronic behaviors extending from metallic and semimetallic states to magnetic and insulating phases. Such diversity demonstrates that the Kagome motif provides a flexible structural platform in which the physical properties can be strongly modified by elemental composition, orbital hybridization, and lattice geometry.

One of the important consequences of Kagome geometry is the appearance of characteristic electronic features such as nearly dispersionless flat bands, van Hove singularities, and Dirac-like band crossings [38–48]. Flat electronic states originate from destructive interference of electronic hopping paths within the Kagome network, whereas van Hove singularities arise at critical points of the band dispersion. These features can produce a strong redistribution of the electronic density of states and considerably influence charge transport and the interaction of a material with electromagnetic radiation. Therefore, the analysis of electronic bands, density of states, and Fermi-surface topology provide an important basis for understanding the optical and transport behavior of Kagome compounds. In particular, the presence of several bands crossing the Fermi level may lead to a multiband metallic state with different carrier mobilities and anisotropic transport characteristics.

Recently, the $\beta Pd_5$ ($\beta$ = Ca, Sr, and Ba) family was theoretically identified as a particularly interesting Pd-based Kagome system. A first-principles investigation reported electronic and phononic flat bands together with van Hove singularities and other characteristic features arising from the Pd Kagome framework [43]. These findings establish $CaPd_5$, $SrPd_5$, and $BaPd_5$ as suitable systems for further investigation beyond their previously discussed quantum electronic behavior. In particular, the high Pd content, metallic electronic structure, and variation of the alkaline-earth element from Ca to Sr and Ba may substantially influence their mechanical strength, optical response, thermal characteristics, and interaction with energetic photons. However, these application-oriented properties have received comparatively less attention than their electronic and Kagome-related characteristics.

The mechanical, optical, thermophysical, and radiation-shielding properties of the $\beta Pd_5$ series are important for assessing their potential applications. Elastic constants and related moduli provide information about mechanical stability and resistance to deformation, while optical parameters describe the interaction of electromagnetic radiation with electrons. Thermophysical quantities such as the Debye temperature, heat capacity, thermal conductivity, and thermal expansion reveal lattice stiffness and temperature-dependent behavior, which may vary with the different atomic masses and sizes of Ca, Sr, and Ba. Radiation-shielding efficiency is commonly evaluated using the mass attenuation coefficient (MAC), half-value layer (HVL), and mean free path (MFP), where higher MAC and lower HVL and MFP indicate better photon attenuation [49–51]. Therefore, a combined investigation of these properties provides a broader understanding of the technological potential of $\beta Pd_5$ compounds.

Motivated by these considerations, the present work performs a systematic first-principles investigation of $\beta Pd_5$ ($\beta$ = Ca, Sr, and Ba) with emphasis on their structural, elastic, electronic, optical, thermophysical, and radiation-shielding properties. The structural and mechanical stability is examined through optimized crystallographic parameters and elastic constants, followed by an analysis of the electronic band structures, density of states, and Fermi surfaces to understand the metallic states. The optical response is investigated through the principal frequency-dependent optical functions, whereas the thermophysical behavior is analyzed to evaluate their temperature-dependent characteristics. Furthermore, the photon-shielding performance is assessed using MAC, HVL, and MFP over a broad photon-energy range. This combined analysis is intended to establish a direct connection between the Kagome-derived electronic structure and the functional mechanical, optical, thermal, and radiation-attenuation behavior of the $\beta Pd_5$ family, providing a broader assessment of these Pd-rich compounds for multifunctional materials applications.

# 2 Computational Methodology

Crystal models of $\beta Pd_5$ ($\beta$ = Ca, Sr, and Ba) was constructed using VESTA [52] based on the hexagonal $CaCu_5$-type structure with space group P6/mmm (No. 191). Structural, electronic, vibrational, and optical properties were investigated through density functional theory (DFT) calculations using the Vienna Ab initio Simulation Package (VASP) [53]. The projector augmented-wave (PAW) method [54] was employed, with exchange–correlation effects described by the Perdew-Burke-Ernzerhof (PBE) functional within the generalized gradient approximation (GGA) [55]. A plane-wave kinetic-energy cutoff of 500 eV and Brillouin zone sampling was conducted using a $\Gamma$-centered k-point mesh with a reciprocal space resolution of $2\pi \times 0.02$ $Å^{-1}$ after testing. The convergence tolerance is $10^{-6}$ eV for total energy and 0.02 eV/Å for all forces. The refractive index, extinction coefficient, reflectivity, absorption coefficient, and optical conductivity were obtained from the frequency-dependent dielectric response.

Phonon calculations were performed separately using Quantum ESPRESSO [56] with optimized norm-conserving Vanderbilt (ONCV) pseudopotentials [57]. The plane-wave kinetic-energy cutoff was set to 80 Ry, with a $12 \times 12 \times 12$ electronic k-point mesh and a $2 \times 2 \times 2$ phonon q-point mesh.

Optical parameters were calculated using the electronic band structure. Photon-shielding properties were evaluated independently using Phy-X/PSD [58], including the mass and linear attenuation coefficients, half-value layer, and mean free path.

# 3 Results and discussion

## 3.1 Structural properties

The optimized $\beta Pd_5$ ($\beta$ = Ca, Sr, Ba) compounds crystallize in the hexagonal P6/mmm (No. 191) structure. The alkaline-earth atom occupies the 1a Wyckoff position, whereas Pd atoms occupy the 2c and 3g positions, forming the characteristic Pd-based Kagome framework.

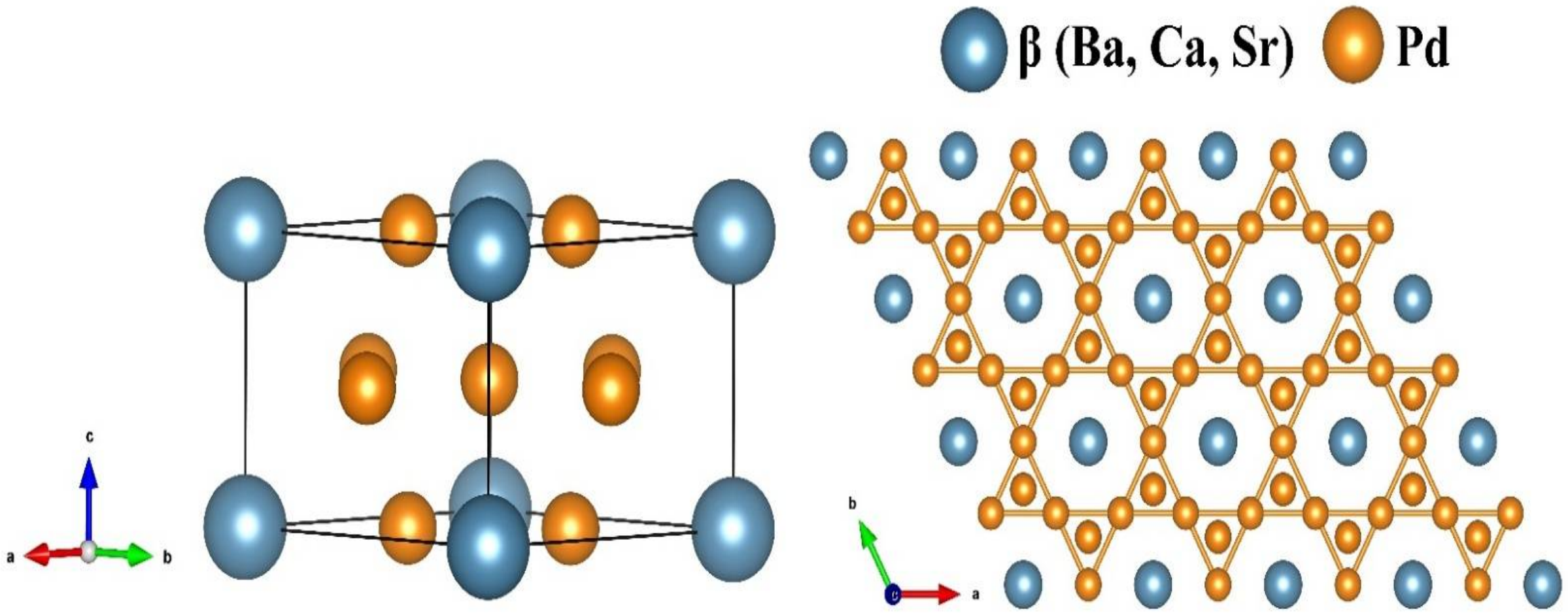

**Figure 1** Optimized crystal structure of $\beta Pd_5$ ($\beta$ = Ca, Sr, Ba) viewed along different crystallographic directions. The blue and orange spheres represent the $\beta$ and Pd atoms, respectively, while the top view highlights the characteristic Pd-based Kagome network.

Figure 1 illustrates the basic structural features schematically. The calculated lattice parameters (a, c) are (5.29, 4.41) Å for $CaPd_5$, (5.341, 4.465) Å for $SrPd_5$, and (5.600, 4.399) Å for $BaPd_5$. The corresponding hexagonal unit-cell volumes are approximately 106.876, 110.306, and 119.470 $Å^3$, respectively. The in-plane lattice parameter a and unit-cell volume increase from $CaPd_5$ to $BaPd_5$, consistent with the increasing size of the alkaline-earth constituent. In contrast, c increases from $CaPd_5$ to $SrPd_5$ and then decreases for $BaPd_5$, indicating an anisotropic and nonmonotonic out-of-plane lattice response dominated by bonding strength.

Assuming one $\beta Pd_5$ formula unit (six atoms) per P6/mmm unit cell, the mass densities estimated from these lattice parameters are 8.890, 9.329, and 9.304 g $cm^{-3}$ for $CaPd_5$, $SrPd_5$, and $BaPd_5$, respectively. $SrPd_5$ is therefore slightly denser than $BaPd_5$; the comparatively stronger photon attenuation reported for $BaPd_5$ cannot be explained by a higher density alone.

## 3.2 Elastic Properties

When a crystalline material is exposed to an external mechanical force, its ability to undergo or resist deformation is determined by its elastic response. This behavior is commonly evaluated through the elastic stiffness constants and the mechanical moduli derived from them. Since these parameters originate from changes in the internal energy of a crystal under strain, they provide valuable information about the strength of atomic interactions and the rigidity of the crystal lattice.

Elastic analysis is therefore an important approach for assessing both the mechanical robustness and the intrinsic stability of a material. Different elastic parameters describe different aspects of the mechanical response and can be used to estimate whether a solid behaves as a relatively stiff, soft, ductile, or brittle material. They are also useful for examining machinability and the extent to which the mechanical response varies with crystallographic direction. Such information is particularly relevant when evaluating a material for applications where resistance to mechanical loading and structural deformation is required.

Crystal symmetry plays an important role in determining the number of elastic constants needed to describe a material. For the hexagonal elastic model used in the present calculations, five independent stiffness coefficients are $C_{11}$, $C_{12}$, $C_{13}$, $C_{33}$, and $C_{44}$; the dependent constant is $C_{66} = (C_{11} - C_{12})/2$. $C_{11}$ and $C_{33}$ describe axial stiffness, $C_{12}$ and $C_{13}$ describe elastic coupling between directions, and $C_{44}$ describes shear resistance. These constants are listed in Table 1.

The calculated elastic constants can also be used to determine whether the crystal is mechanically stable. For a stable structure, an infinitesimal strain should not lower the elastic energy of the system in such a way that spontaneous deformation occurs. This requirement is expressed through the Born mechanical stability criteria [59,60]. These criteria impose specific mathematical restrictions on the independent elastic constants and provide a convenient way of examining the stability of a crystal against small homogeneous distortions. The mechanical stability of the investigated compounds can be assessed by checking whether their calculated elastic constants satisfy the following Born stability conditions [59,60]:

$$C_{44} > 0, (C_{11} > |C_{12}|)0, (C_{11} + C_{12})\, C_{33} > 2(C_{13})^2, \tag{1}$$

Different elastic moduli describe how a material responds to different modes of uniform mechanical loading. The bulk modulus provides a measure of the ability of a solid to withstand uniform compression and therefore represents its resistance to changes in volume when hydrostatic pressure is applied. The shear modulus, on the other hand, indicates the resistance of a material to shear or deviatoric deformation, where the shape of the solid changes while its volume remains nearly unchanged. Young’s modulus (Y) describes the stiffness of a material under uniaxial tensile or compressive loading and expresses the resistance of the solid to a change in length along the direction of the applied stress. Hence, a larger value of (Y) generally corresponds to a more rigid material with a greater resistance to longitudinal deformation. Depending on the extent of plastic deformation that occurs before fracture, crystalline solids are generally described as either ductile or brittle. Several elastic parameters can be used to predict this mechanical tendency. Among the most commonly employed indicators are Pugh’s modulus ratio (B/G), Poisson’s ratio ($\sigma$) [61]. These quantities provide useful information about the ability of a material to accommodate deformation under an applied mechanical load.

Pugh introduced an empirical relationship between the bulk and shear moduli as a convenient criterion for distinguishing ductile materials from brittle ones. According to this criterion, (B/G = 1.75) represents the approximate boundary between the two types of mechanical behavior. Materials having (B/G < 1.75) are generally considered brittle, whereas those with (B/G > 1.75) are expected to exhibit ductile behavior [61]. For $βPd_5$, the calculated (B/G) ratios are 2.454 ($BaPd_5$), 2.247 ($CaPd_5$), and 2.270 ($SrPd_5$), all above the critical value of 1.75. This result therefore indicates that $βPd_5$ compounds are expected to possess significantly ductile mechanical character. Machinability (calculated in **Table 2**) describes how easily a material can be cut, shaped, drilled, or processed by conventional machining methods without excessive tool wear or damage to the material.

In elastic-property studies, machinability is often estimated using the machinability index:

$$\mu_M = \frac{B}{C_{44}}, \tag{2}$$

where B is the bulk modulus. A higher $\mu_M$ generally indicates better machinability, meaning the material can be mechanically processed more easily, while a lower value suggests greater resistance to machining. The machinability indices of the Kagome materials are high and are presented in Table 2.

**Table 1** Calculated elastic constants of $βPd_5$ (β = Ca, Sr, Ba), including Pugh ratio, and Poisson’s ratio

| Compound | $C_{11}$ | $C_{12}$ | $C_{44}$ | $C_{13}$ | $C_{33}$ | B/G | $\sigma$ | Ref. |
| --- | --- | --- | --- | --- | --- | --- | --- | --- |
| **$BaPd_5$** | 135.530 | 71.490 | 50.120 | 78.050 | 185.100 | 2.454 | 0.321 | |
| **$CaPd_5$** | 174.770 | 80.140 | 50.070 | 78.450 | 224.820 | 2.247 | 0.306 | This work |
| **$SrPd_5$** | 156.910 | 73.850 | 50.980 | 78.359 | 207.010 | 2.270 | 0.308 | |

**Table 2** Calculated bulk modulus (B), shear modulus (G), Young’s modulus (Y), machinability index ($\mu_M$) of $βPd_5$ (A = Ca, Sr, Ba).

| Compound | $B$ | $G$ | $Y$ | $\mu_M$ | Ref. |
| --- | --- | --- | --- | --- | --- |
| **$BaPd_5$** | 99.960 | 40.740 | 107.602 | 1.994 | |
| **$CaPd_5$** | 115.855 | 51.565 | 134.710 | 2.314 | This work |
| **$SrPd_5$** | 108.138 | 47.646 | 124.634 | 2.121 | |

## 3.3 Electronic band structure and density of states

The calculated orbital-projected electronic band structures of $CaPd_5$, $SrPd_5$, and $BaPd_5$ are presented along the high-symmetry path, where the Fermi energy ($E_F$) is taken as 0 eV (Figure 2).

The calculations were performed both without and with spin-orbit coupling (SOC) in order to understand the influence of relativistic effects on the electronic states.

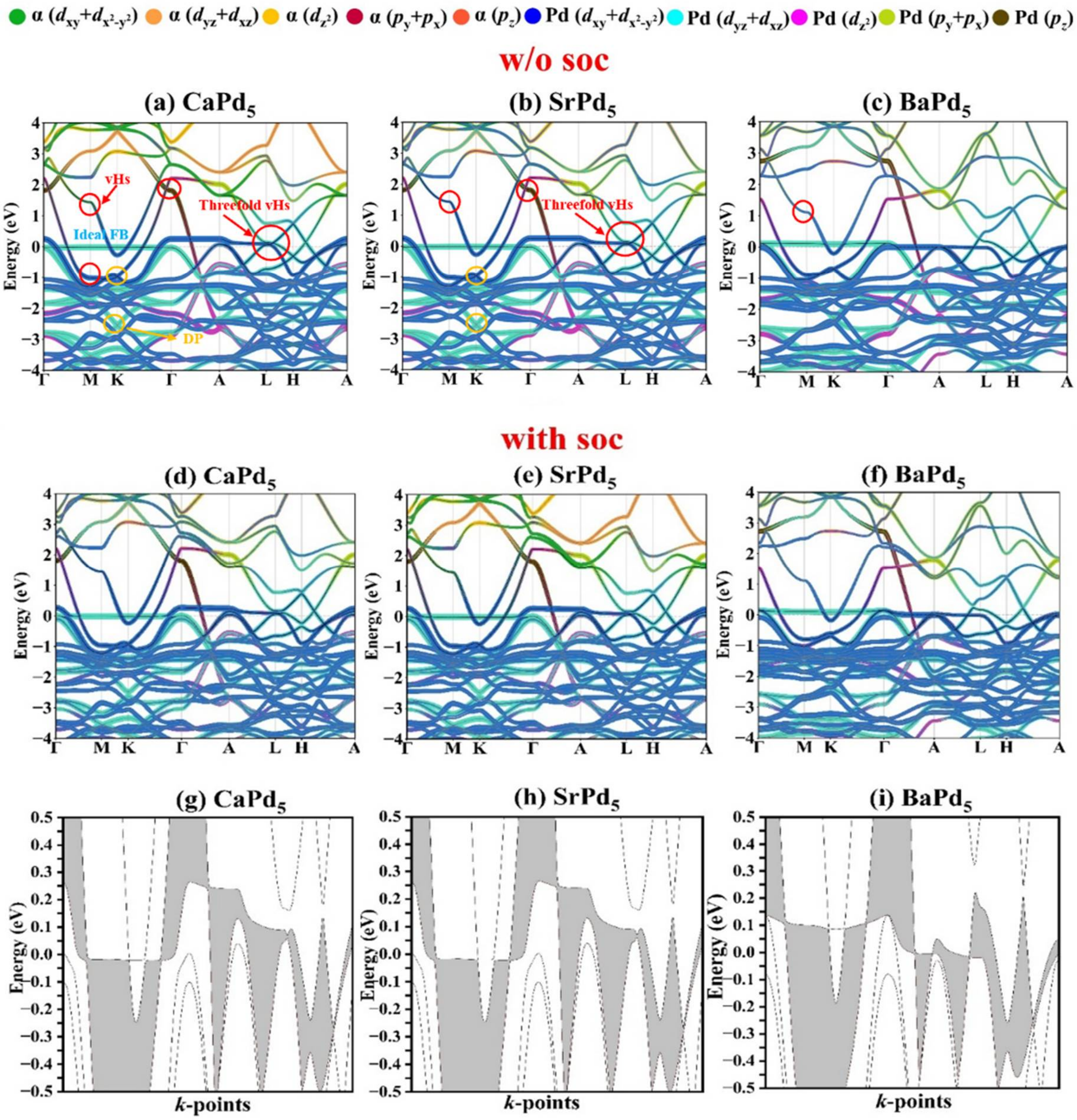

**Figure 2** Orbital-projected electronic band structures of $CaPd_5$, $SrPd_5$, and $BaPd_5$ calculated without and with spin-orbit coupling (SOC). Panels (a-c) show the band structures without SOC, panels (d-f) correspond to the SOC calculations, and panels (g-i) present enlarged views of the electronic bands near the Fermi level. The Fermi energy is set to 0 eV.

A common feature of all three compounds is the presence of several bands crossing the Fermi level. Therefore, no energy gap exists between the occupied and unoccupied states, confirming the metallic nature of $CaPd_5$, $SrPd_5$, and $BaPd_5$.

Among the three compounds, the band structures of $CaPd_5$ and $SrPd_5$ are remarkably similar. This similarity is understandable because Ca and Sr occupy the same crystallographic site and produce a similar electronic environment around the Pd network. In both compounds, a large number of relatively dispersive bands are observed below the Fermi level, while several bands also approach or cross. The highly dispersive bands indicate the presence of relatively mobile electronic states. Such a metallic band structure is generally favorable for electronic transport because no additional excitation energy is required to move electrons into conducting states.

An interesting feature is the presence of a nearly dispersionless or flat band very close to the Fermi level, particularly clear in $CaPd_5$ and $SrPd_5$. For $BaPd_5$, extended parts of the Brillouin zone is occupied by flat bands right on the Fermi level. Therefore, flat band electronic characteristics dominates in $BaPd_5$ most strongly. Unlike strongly dispersive bands, the energy of a flat band changes only slightly with momentum. Therefore, the corresponding electronic states have a low group velocity, high electronic energy density of states, and comparatively large effective mass. When such a flat band occurs close to Fermi level, it can increase the number of electronic states available within a narrow energy range. Consequently, the coexistence of dispersive metallic bands and a nearly flat band makes the electronic structure of these compounds more interesting than that of a simple conventional metal.

Several characteristic features are also visible around the high-symmetry points. In the calculated bands of $CaPd_5$ and $SrPd_5$, the marked extrema around the regions are associated with van Hove singularity (vHs) features [62]. In particular, the feature around the point occurs quite close to the Fermi energy and is identified in the figure as a threefold vHs. A van Hove singularity originates from a critical point of the band dispersion, where the electronic velocity becomes small and the DOS is enhanced. Therefore, a vHs located near Fermi energy can considerably influence the low-energy electronic response and transport characteristics. However, the present band calculations alone are not sufficient to conclude a specific many-body state; it mainly shows that these compounds contain electronic features that may be sensitive to changes of Fermi level, pressure, or carrier concentration.

Dirac point also has been seen in $CaPd_5$ and $SrPd_5$ (orange circles in Figure 2 a-b). Here, two dispersive electronic bands approach and cross each other with an approximately linear character. Since this Dirac-like crossing is located considerably below the Fermi level, it is not expected to dominate the normal low-energy transport of the relevant compounds. Its presence indicates a non-trivial form of band connectivity in the occupied electronic states. A shift of the chemical potential would be required to bring this feature closer to the Fermi energy. Application of pressure or suitable elemental doping may induce this shift.

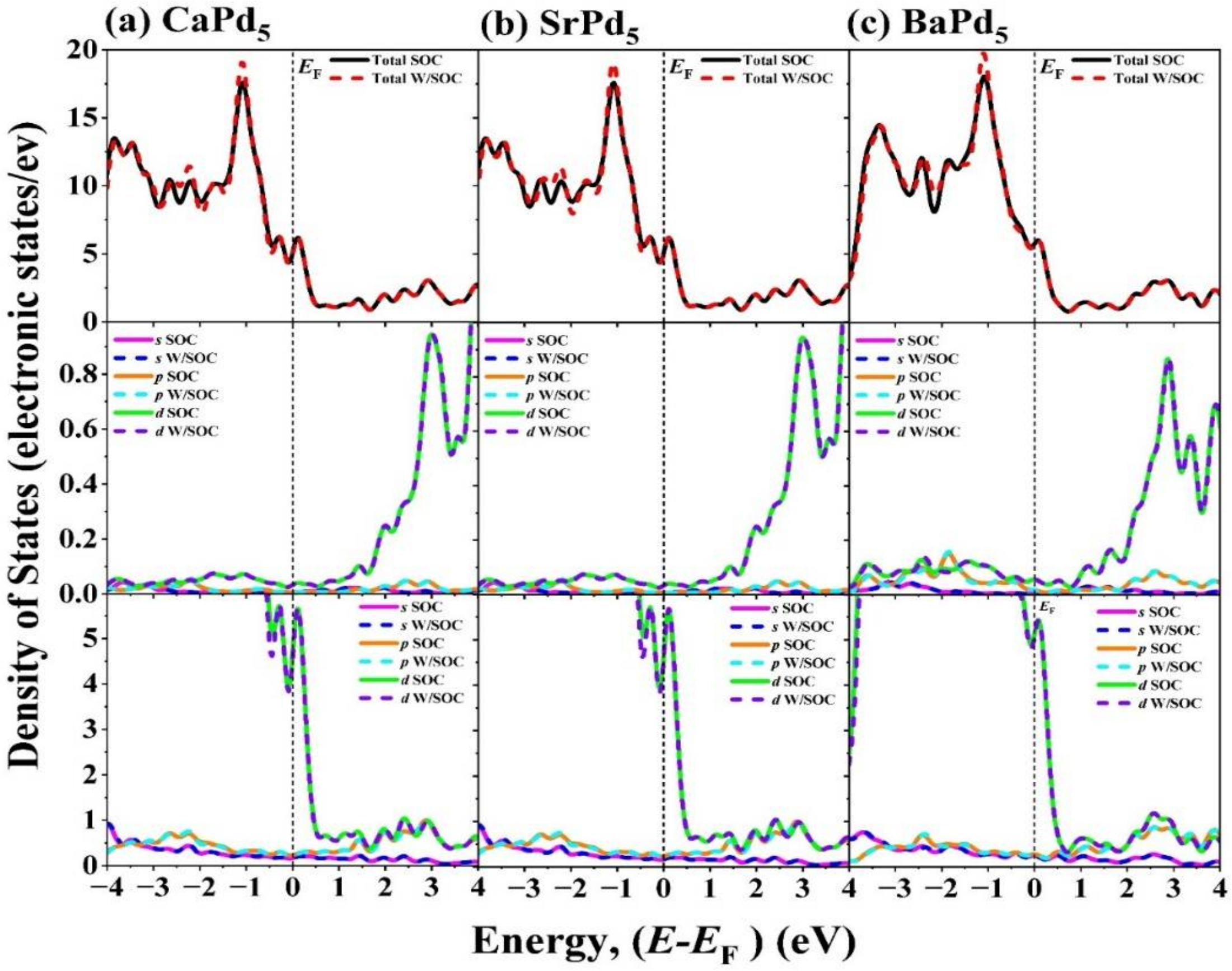

**Figure 3** Calculated total and orbital-projected density of states (DOS) of $CaPd_5$, $SrPd_5$, and $BaPd_5$ with and without spin-orbit coupling. The upper panels represent the total DOS, whereas the lower panels show the orbital-resolved contributions of the constituent atoms. The Fermi level is fixed at 0 eV.

The orbital-resolved character of the bands gives further information about their origin. Around the Fermi level and throughout most of the occupied energy range, the bands are mainly associated with Pd orbitals. In particular, strong contributions can be observed from the Pd-d states. In contrast, the Ca/Sr/Ba-derived states become prominent mainly in some of the higher-energy unoccupied bands. Therefore, the low-energy metallic behavior is controlled primarily by the Pd sublattice. In all three Kagome compounds, the Fermi level lie in between a lower energy pseudogap and higher energy peak in the total density of states (TDOS) profiles. This indicates that a small negative shift in the Fermi energy can enhance the electronic stability significantly, whereas a small positive shift can lead to electronic instability.

The inclusion of SOC does not change the overall metallic character of any of the three compounds. After SOC is considered, several bands still cross, and the main shape of the band dispersion remains similar to the result obtained without SOC. However, closer inspection shows small changes in the position and separation of some bands, especially close to band crossings and high-symmetry points. These changes arise because SOC couples the spin degree of freedom with the orbital angular momentum and can therefore remove or reduce some orbital degeneracies. The effect is more important around those regions where two or more bands are very close in energy.

For $CaPd_5$ and $SrPd_5$, SOC produces comparatively moderate changes, and their band structures remain almost identical even after SOC is included. In $BaPd_5$, the modification is somewhat more noticeable in several energy regions (see, for example, the TDOS profile of $BaPd_5$). This behavior is reasonable considering that Ba is heavier than Ca and Sr and consequently relativistic effects can become stronger in the Ba-containing compound. At the same time, Pd itself is a relatively heavy transition-metal element and provides the dominant d-states near $E_F$ so SOC effects are present in the whole $APd_5$ series. Importantly, SOC does not open an insulating gap at the Fermi level, and hence all three materials remain metallic.

The low-energy SOC plots further support this behavior. Several bands occur within only a few tenths of an electron volt from $E_F$, and their positions are slightly modified by SOC. This means that the Fermi surface is formed from more than one electronic band rather than from a single isolated band. Such a multiband Fermi-level electronic structure can provide several available channels for electronic transport. The small SOC-induced shifts may change the finer Fermi-surface geometry, although a full Fermi-surface calculation would be required to discuss this quantitatively.

The total density of states provides results consistent with the band structures. The magnitude of TDOS at $E_F$ is appreciable in all three systems. $CaPd_5$ and $SrPd_5$ again show almost identical DOS profiles, whereas $BaPd_5$ exhibits some redistribution of the electronic states, particularly in the occupied energy region.

The orbital-resolved DOS further confirms that the d-states provide the dominant contribution around the Fermi level, whereas the contributions from s- and p-states are much weaker. This agrees directly with the orbital-projected band structures, where Pd derived bands form most of the d-electronic states in the vicinity of $E_F$. Therefore, the electrical conductivity of these materials can be mainly attributed to the partially occupied Pd-d states. The contribution of s- and p-orbitals becomes more noticeable in some energy regions away from the Fermi level.

A comparison between the DOS calculated with and without SOC (Figure 3) shows that the solid and dashed curves largely overlap. Thus, SOC causes local redistribution and splitting of electronic states rather than a complete reconstruction of the electronic structure. Small differences are particularly visible close to sharp DOS peaks, where even a weak band splitting can produce a noticeable variation in DOS. The changes are somewhat clearer for $BaPd_5$.

## 3.4 Fermi surface

The calculated Fermi surfaces of $CaPd_5$, $SrPd_5$, and $BaPd_5$ consist of four bands crossing the Fermi level, confirming their multiband metallic character. The first two bands mainly form small, closed pockets at the $\Gamma$-point, while the other two bands lead to larger and more complex three-dimensional Fermi sheets (Figure 4). $CaPd_5$ and $SrPd_5$ exhibit very similar Fermi-surface shapes and Fermi-velocity distributions, indicating closely related electronic structures. In contrast, $BaPd_5$ shows somewhat larger pockets and stronger high-velocity regions, especially for the third band (n = 3). The variation of Fermi velocity over the different sheets indicates anisotropic carrier transport in these compounds. Overall, the coexistence of small pockets and extended warped sheets reflects the complex multiband nature of the $\beta Pd_5$ ($\beta$ = Ca, Sr, Ba) Kagome systems.

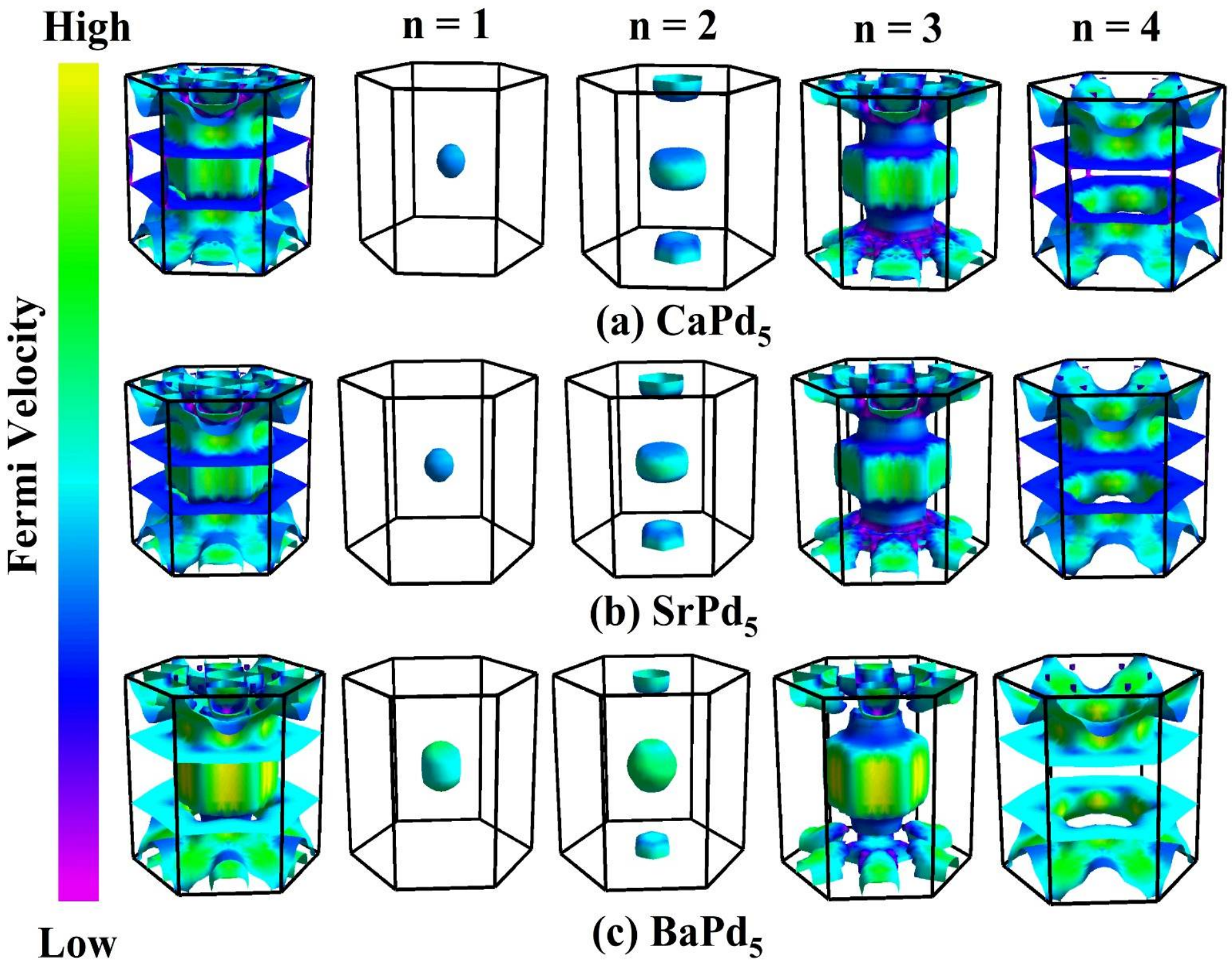

**Figure 4** Calculated Fermi surfaces of $CaPd_5$, $SrPd_5$, and $BaPd_5$, showing the contributions from the four bands crossing the Fermi level. The color scale represents the Fermi velocity from low to high values.

## 3.5 Optical properties

The calculated optical properties of $CaPd_5$, $SrPd_5$, and $BaPd_5$ along the [100] and [001] crystallographic directions are shown in Figure 5. The optical response is described through the real and imaginary parts of the dielectric function, refractive index, extinction coefficient, absorption coefficient, optical conductivity, reflectivity, and energy-loss function. All these parameters describe completely the interaction between electromagnetic radiation and matter and are important for exploration of optoelectronic potential of materials for possible applications.

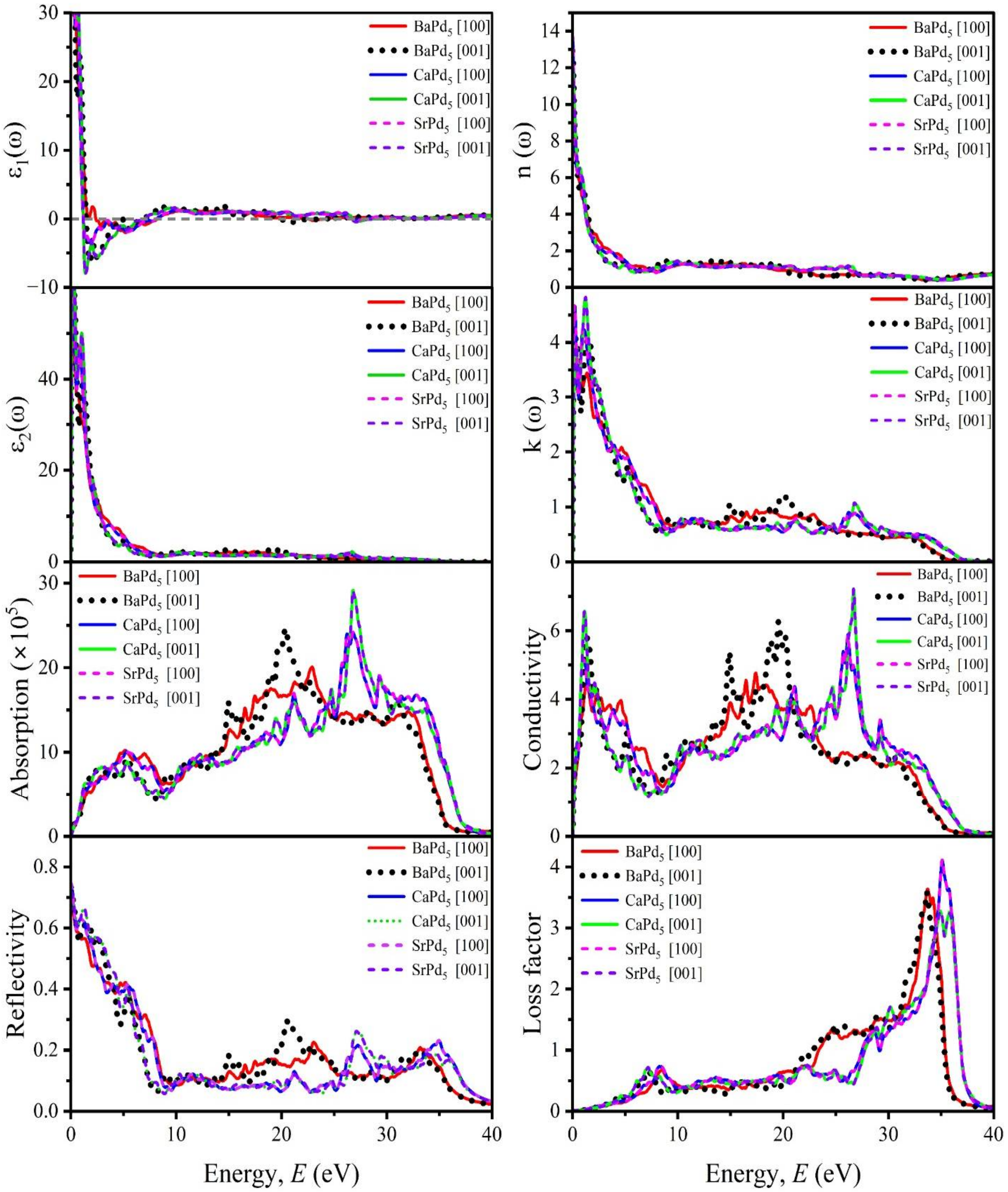

**Figure 5** Calculated photon-energy-dependent optical properties of $CaPd_5$, $BaPd_5$ and $SrPd_5$ for [100] and [001] electric field polarization directions. The panels show real ($\varepsilon_1$) and imaginary ($\varepsilon_2$) parts of the dielectric function, refractive index (n), extinction coefficient (k), absorption coefficient, optical conductivity, reflectivity, and energy-loss factor.

In general, all three compounds show a strong optical response over a wide photon-energy range. Some differences between the [100] and [001] components are clearly visible, indicating optical anisotropy. $BaPd_5$ shows comparatively stronger directional differences in several energy regions, whereas the optical spectra of $CaPd_5$ and $SrPd_5$ are more similar to each other.

The real part of the dielectric function $\varepsilon_1(\omega)$, has a large positive value in the low-energy limit for all three compounds and decreases very rapidly with increasing photon energy. Shortly after this decrease, $\varepsilon_1(\omega)$ becomes negative over part of the low-energy region, particularly for $CaPd_5$ and $SrPd_5$ where a pronounced minimum can be seen at around 1-2 eV. Negative values of $\varepsilon_1(\omega)$ indicate a metal-like optical response, in agreement with the metallic electronic structures of these compounds. With further increase in energy, $\varepsilon_1(\omega)$ passes through zero several times and shows a broad positive feature roughly in the 10-17 eV region. Above about 25-30 eV, its magnitude becomes relatively small and gradually approaches zero. The zero crossings of $\varepsilon_1(\omega)$, especially when accompanied by a small value of $\varepsilon_2(\omega)$, are related to plasma-like electronic excitations.

The imaginary part $\varepsilon_2(\omega)$, is large at low photon energy and then decreases sharply. This strong low-energy response is expected for metallic systems because free electronic transitions are available without the presence of a finite band gap. The spectra of the three compounds remain finite over a broad energy range, showing that several interband transitions contribute to the optical response. $CaPd_5$ and $SrPd_5$ display very similar profiles, whereas $BaPd_5$ presents somewhat different intensities, particularly between about 15 to 25 eV. At higher energies, $\varepsilon_2(\omega)$ gradually decreases toward zero, indicating a reduction in the probability of further optical transitions.

The refractive index, $n(\omega)$ is also very high in the low-energy region. Such high value of refractive index is useful in photonics, optoelectronics, nanotechnology, optical communication, solar energy conversion, imaging, sensing and quantum technologies. Refractive index decreases rapidly during the first few electron volts and becomes close to about 1-2 over a large part of the intermediate-energy region. Several small peaks and shoulders are observed because the refractive behavior follows the energy-dependent electronic polarization of the compounds. The difference between the [100] and [001] components are noticeable at low photon energies but becomes smaller at higher energies. The extinction coefficient, $k(\omega)$, shows a sharp maximum at approximately 1 eV, reaching values of around 4-5. This large low-energy extinction coefficient suggests substantial attenuation of incident electromagnetic radiation inside the materials. After the first maximum, $k(\omega)$ decreases, although additional structures appear at higher energies. A broad enhancement is particularly visible for $BaPd_5$ in the region of about 15-22 eV, while $CaPd_5$ and $SrPd_5$ show a more pronounced feature close to 27-28 eV.

The absorption spectra show that all three compounds can absorb electromagnetic radiation over a very broad energy interval. Absorption begins from the low-energy region rather than showing a clear absorption threshold, which again agrees with their metallic nature. The absorption increases considerably above a few electron volts and remains very strong throughout a large part of the ultraviolet and higher-energy region. A first broad feature appears around 4-6 eV, followed by a small reduction around 8-10 eV. Above 10 eV, the absorption increases again and develops several strong peaks. For $BaPd_5$, particularly for [001] polarization direction, a broad and intense absorption feature is observed around 18-22 eV. In contrast, $BaPd_5$ and $SrPd_5$ exhibit their strongest absorption peak at approximately 27 eV, where the absorption reaches above $10^6$ in the plotted units. Strong absorption is also retained up to about 34-35 eV, followed by a rapid decrease toward zero near 38-40 eV. Thus, these compounds are particularly efficient absorbers in the high-energy ultraviolet region.

The optical conductivity spectra closely follow the behavior observed in the absorption and spectra. A sharp conductivity peak appears at very low photon energy, followed by a decrease around 7-9 eV. This finite low-energy optical conductivity is another indication of their metallic character and is consistent with the bands crossing the Fermi level. At higher energies, the conductivity increases again due to interband electronic transitions. $BaPd_5$ shows a broad conductivity enhancement between approximately 15 and 22 eV, with the [001] component being especially strong. On the other hand, $CaPd_5$and $SrPd_5$ exhibit a prominent conductivity peak around 27 eV, reaching values close to 7 in the plotted scale. The close correspondence between the absorption and conductivity maxima indicates that these strong optical features originate from intense photon-induced electronic transitions.

The reflectivity is relatively high in the low-energy region for all three compounds. Near zero photon energy, the reflectivity is approximately 0.6-0.7, indicating that around 60-70% of incident electromagnetic radiation can be reflected in this energy limit. The reflectivity then decreases with increasing energy and reaches a comparatively low value around 8-10 eV. Several smaller peaks appear afterward due to changes in the dielectric response. $BaPd_5$ exhibits a noticeable reflectivity enhancement around 20-23 eV, particularly for [001] channel, while $CaPd_5$ and $SrPd_5$ show a stronger feature around 27-28 eV. Above approximately 35 eV, the reflectivity decreases rapidly and approaches very small values. The relatively high low-energy reflectivity together with strong higher-energy absorption indicates that these compounds interact differently with radiation depending on the photon-energy range.

Finally, the energy-loss function describes the energy lost by fast-moving electrons passing through the material and is particularly useful for identifying collective plasma oscillations. At low photon energies, the loss function is comparatively small, although weak peaks appear around 7-9 eV. It gradually increases at higher energies and develops the most pronounced peaks in the 34-36 eV region. $BaPd_5$, particularly for [001] polarization, shows its main loss peak at a slightly lower energy than $CaPd_5$ and $SrPd_5$. The maximum loss peaks of $CaPd_5$ and $SrPd_5$ occur approximately around 35-36 eV. These intense peaks can be associated with bulk plasmon excitations, where collective oscillations of the valence electrons occur. Above the principal plasmon energy, the loss function falls rapidly toward zero.

Overall, the optical spectra of $BaPd_5$, $CaPd_5$, and $SrPd_5$ are consistent with their metallic electronic nature. Their finite low-energy absorption and conductivity, high low-energy reflectivity, negative regions of, $\varepsilon_1(\omega)$ and strong plasmon-loss peaks are characteristic of materials containing free and weakly bound conducting electrons. $CaPd_5$ and $SrPd_5$ possess very similar optical responses, while $BaPd_5$ shows comparatively stronger anisotropy, especially in the intermediate-energy region. The strong absorption and optical conductivity extending over a broad energy range suggest that these Pd-based compounds may be interesting for optical and optoelectronic applications involving ultraviolet and high-energy electromagnetic radiation.

## 3.6 Radiation shielding properties

The radiation-shielding performance of $CaPd_5$, $SrPd_5$, and $BaPd_5$ was investigated using the mass attenuation coefficient (MAC), half-value layer (HVL), and mean free path (MFP), which are widely used parameters for evaluating the attenuation ability of shielding materials [49]. A higher MAC together with lower HVL and MFP generally indicates better shielding efficiency.

As shown in Figure 6(a) the MAC plot, all three compounds exhibit high attenuation at low photon energies, followed by a rapid decrease with increasing photon energy. This behavior is mainly associated with the dominance of the photoelectric absorption process in the low-energy region, whose interaction probability decreases strongly as the photon energy increases [49,50]. At intermediate energies, Compton scattering becomes the dominant photon-matter interaction, leading to a slower variation of MAC. At energies above 1.022 MeV, pair production becomes energetically possible and gradually contributes to the attenuation process [49–51]. The small irregularity observed in the low-energy region is related to the absorption-edge behavior of the constituent atoms.

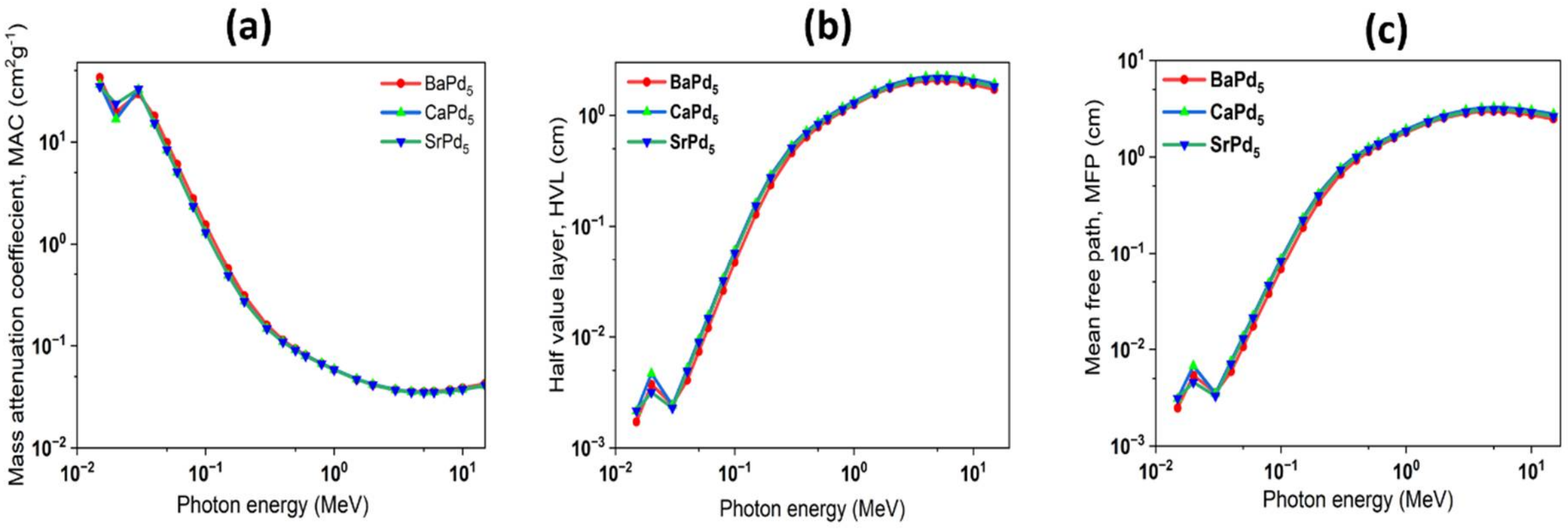

**Figure 6** Photon-energy-dependent radiation-shielding parameters of $CaPd_5$, $SrPd_5$, and $BaPd_5$: (a) mass attenuation coefficient (MAC), (b) half-value layer (HVL), and (c) mean free path (MFP).

The HVL curves [Figure (6-b)] and MFP curves [Figure (6-b)] show an opposite trend to MAC. Both quantities increase strongly with photon energy because high-energy photons have greater penetration ability and therefore require a larger material thickness for effective attenuation [49–51]. At the highest investigated energies, a slight reduction in HVL and MFP is observed, consistent with the increased contribution of pair-production processes. Among the investigated compounds, $BaPd_5$ generally shows slightly higher MAC and lower HVL and MFP values, indicating comparatively better photon-shielding performance, while $CaPd_5$ and $SrPd_5$ display very similar attenuation characteristics. Overall, the obtained results suggest that the $βPd_5$ (β = Ba,

Ca, Sr) compounds possess promising radiation-shielding characteristics over a broad photon-energy range. For example, HVL for Pb to shield gamma radiation from Co-60 is around 1.25 cm.

## 3.7 Phonon Dispersion

The calculated phonon dispersion spectra together with the corresponding phonon density of states (PhDOS) of $BaPd_5$, $CaPd_5$, and $SrPd_5$ are presented in Figure 7. For all three compounds, the phonon branches remain in the positive-frequency region throughout the selected high-symmetry paths, while the acoustic branches approach zero frequency at the Γ-point.

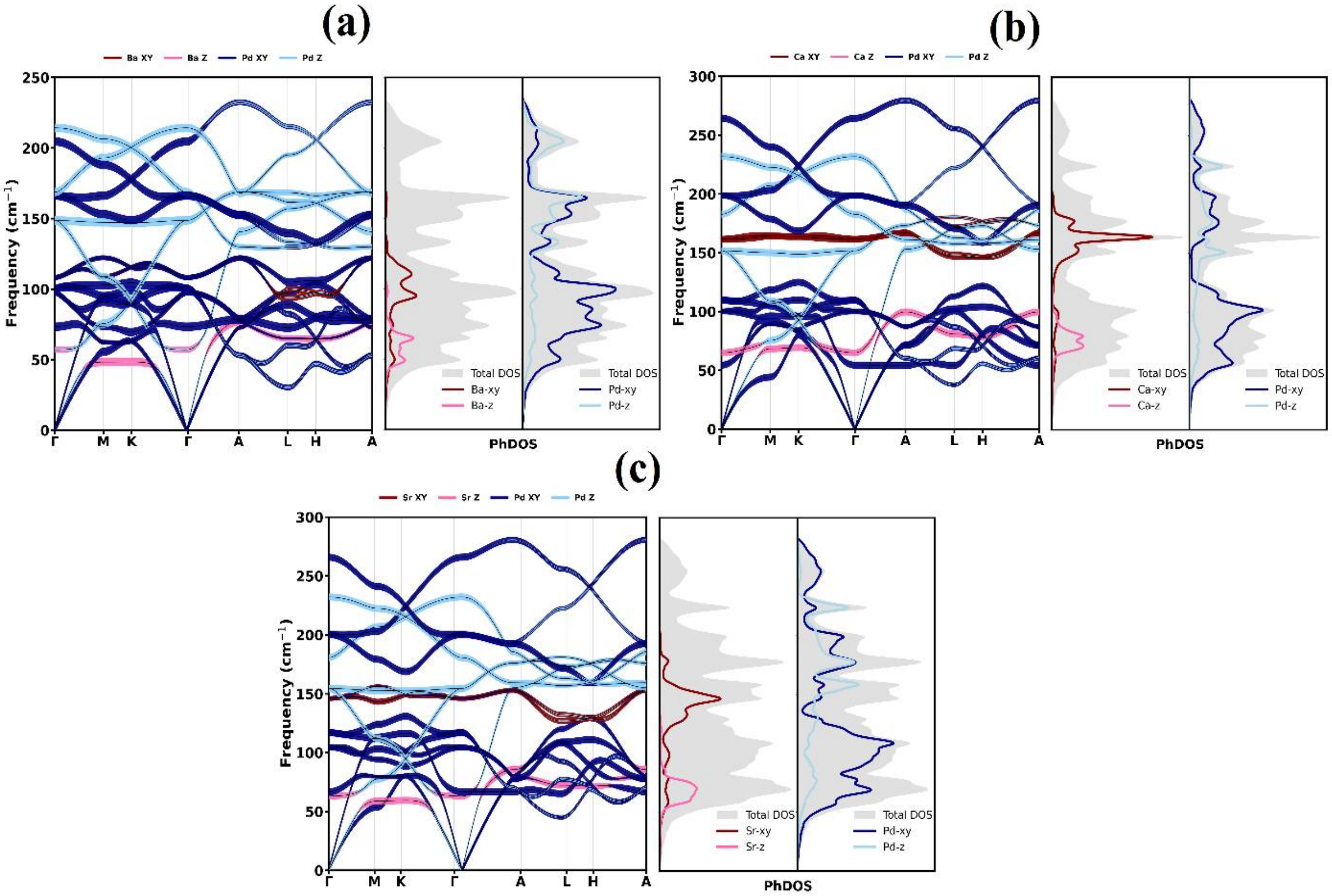

**Figure 7** Calculated phonon dispersion curves and corresponding phonon density of states (PhDOS) of (a) $BaPd_5$, (b) $CaPd_5$, and (c) $SrPd_5$ along the selected high-symmetry directions of the Brillouin zone. The absence of imaginary phonon frequencies indicates the dynamical stability of the investigated compounds.

No imaginary or negative phonon modes are observed, confirming that $BaPd_5$, $CaPd_5$, and $SrPd_5$ are dynamically stable in their optimized crystal structures. The phonon spectra contain several closely spaced and strongly dispersive branches, reflecting the relatively complex lattice dynamics of the Pd-based Kagome structures.

A clear difference in the characteristic phonon frequencies can be observed across the series. $BaPd_5$ exhibits a comparatively softer vibrational spectrum, with its highest phonon modes extending only to approximately 230 $cm^{-1}$, whereas the upper branches of $CaPd_5$ and $SrPd_5$ reach roughly 275-280 $cm^{-1}$. This trend is mainly related to the different masses of the alkaline-earth atoms. The heavier Ba atom produces lower-frequency lattice vibrations, while the lighter Ca atom favors relatively higher-frequency modes. $SrPd_5$ shows an intermediate behavior, although its highest-frequency branches remain close to those of $CaPd_5$. This mass-dependent softening from Ca to Ba is also consistent with the calculated Debye temperatures reported in the present work, which decrease from 307.69 K for $CaPd_5$ to 285.85 K for $SrPd_5$ and 256.82 K for $BaPd_5$. Since the Debye temperature reflects the characteristic energy scale of lattice vibrations and is related to lattice stiffness, the lower value for $BaPd_5$ is consistent with its comparatively softer phonon spectrum.

The projected phonon characteristics further show that the Pd vibrations are distributed over a broad frequency range, indicating that the Pd sublattice makes a major contribution to the lattice dynamics of all three compounds. In contrast, the vibrational contribution associated with the alkaline-earth element is more localized in particular frequency regions and shifts systematically depending on atomic mass. In $BaPd_5$, Ba-related vibrations are concentrated at relatively lower frequencies, whereas Ca-related modes appear at higher frequencies in $CaPd_5$, with $SrPd_5$ showing intermediate behavior. The considerable overlap between the different phonon branches indicates coupling between the vibrations of the alkaline-earth atoms and the Pd framework rather than completely separated vibrational regions. Overall, the phonon dispersion and PhDOS results not only establish the dynamical stability of the $\beta Pd_5$ ($\beta$ = Ca, Sr, Ba) family but also reveal a systematic softening of lattice vibrations with increasing atomic mass from Ca to Sr and Ba.

## 3.8 Thermo-physical properties

### 3.8.1 Debye temperature

The Debye temperature ($\Theta_D$) is an important thermophysical parameter that describes the characteristic energy scale of lattice vibrations in a crystalline solid. Physically, it is associated with the maximum phonon frequency within the Debye approximation and provides useful information about the stiffness of the crystal lattice and the strength of interatomic interactions. Therefore, the Debye temperature is closely connected with several material properties, including elastic behavior, specific heat, lattice thermal conductivity, melting temperature, vacancy formation energy, and phonon dynamics. A comparatively high Debye temperature generally indicates stronger interatomic bonding and a relatively rigid lattice, whereas a lower value is usually associated with softer lattice vibrations [63].

The Debye temperature is also useful for separating the low- and high-temperature regimes of lattice dynamics. When the temperature is considerably higher than $\theta_D$, most available phonon modes become thermally populated, and the vibrational behavior gradually approaches the classical limit. In this regime, the average thermal energy associated with the lattice modes becomes comparable to $k_BT$. In contrast, when, the high-frequency phonon modes are only partially excited and quantum effects become increasingly important. Consequently, the Debye temperature provides a convenient measure for understanding the temperature dependence of heat capacity and phonon-mediated thermal transport [63,64].

Several theoretical and experimental approaches can be employed to estimate $\Theta_D$. Among them, the elastic-constant-based method is widely used because acoustic phonon velocities can be directly related to the elastic response of a material. At sufficiently low temperatures, when the lattice excitation is mainly governed by acoustic phonons, the Debye temperatures obtained from elastic constants and low-temperature heat-capacity measurements are expected to show reasonable agreement. In the present work, the Debye temperature is evaluated using the average sound velocity ($v_m$) according to the following expression [65]:

$$\Theta_D = \frac{h}{k_B}\left[\left(\frac{3n}{4\pi}\right)\frac{N_A \rho}{M}\right]^{1/3} v_m, \tag{3}$$

In the equation, $h$ represents Planck’s constant, $k_B$ is the Boltzmann constant, n denotes the number of atoms in the unit cell, $N_A$ is Avogadro’s number, $\rho$ is the mass density, and M is the molar mass.

### 3.8.2 Melting temperature

The melting temperature ($T_m$) is another prominent thermophysical quantity because it indicates the approximate upper-temperature limit at which a crystalline material can retain its solid-state structure. It is strongly related to the cohesive strength and interatomic bonding within a crystal. Materials possessing stronger chemical bonds and higher elastic stiffness usually require more thermal energy to overcome the restoring forces holding the atoms at their equilibrium lattice positions and consequently tend to exhibit higher melting temperatures [64].

The melting temperature is also relevant when considering materials for high-temperature engineering applications. In general, materials with a high $T_m$ are expected to possess relatively strong cohesive interactions and better resistance against thermally induced structural degradation. Furthermore, melting temperature may be correlated with other physical characteristics, including thermal expansion, mechanical strength, and lattice stability [65]. Although an exact melting temperature normally requires experimental measurements or detailed finite-temperature simulations, useful theoretical estimates can be obtained from elastic parameters. For these compounds, the melting temperature is estimated using the empirical relationship between the melting temperature and longitudinal elastic constant as reported in Ref. [66].

### 3.8.3 Lattice thermal conductivity

Heat transport in crystalline solids can occur through both charge carriers and lattice vibrations. In metallic systems, the electronic contribution can be significant because of the presence of mobile conduction electrons, while the lattice contribution originates from the propagation of phonons through the crystal. The relative contribution of these two mechanisms depends strongly on temperature, electronic structure, phonon population, and the different scattering processes present in the material. For understanding the intrinsic phonon-mediated heat-transport behavior, the lattice thermal conductivity ($K_{ph}$) is therefore an important thermophysical quantity.

The magnitude of lattice thermal conductivity provides information about how efficiently thermal energy can be transferred through lattice vibrations under an applied temperature gradient. Materials with relatively low lattice thermal conductivity are desirable for several thermal-management and energy-conversion technologies, particularly thermoelectric devices, thermal-barrier coatings, and solid-state refrigeration, where suppression of heat flow is advantageous. Conversely, materials with high thermal conductivity are useful when rapid heat dissipation is required, such as in electronic and microelectronic components.

Lattice thermal conductivity is strongly influenced by phonon velocities, atomic masses, interatomic bonding, crystal volume, anharmonicity, and phonon-phonon scattering. In particular, strong lattice anharmonicity enhances phonon scattering and generally suppresses heat transport. In the present work, the temperature-dependent lattice thermal conductivity is estimated using the well-established Slack model [67]:

$$K_{ph}(T) = A(\gamma)\frac{M_{av}\Theta_D{}^3\delta}{\gamma^2 n^{\frac{2}{3}}T}, \tag{4}$$

where $\bar{M}$ is the mean atomic mass (total formula mass divided by six, in kg $mol^{-1}$), $\Theta_D$ is the Debye temperature (K), $\delta = (V_{cell}/6)^{(1/3)}$ is the cube root of the average atomic volume (m), $n = 6$ is the number of atoms in the unit cell, T is the absolute temperature (K), and $\gamma$ is the acoustic Grüneisen parameter.

The Slack expression shows that lattice thermal conductivity scales approximately as $K_{ph} \propto \Theta_D{}^3/(\gamma^2 T)$ when the remaining parameters are held constant. Thus, higher Debye temperature favors phonon-mediated heat transport, whereas rising temperature and stronger lattice anharmonicity tend to reduce it by increasing phonon scattering.

The Grüneisen parameter ($\gamma$) is widely used to quantify the anharmonicity of lattice vibrations. It describes how characteristic phonon frequencies change with crystal volume and is consequently related to several thermodynamic quantities, including thermal expansion, bulk modulus, heat capacity, and thermal conductivity. A larger Grüneisen parameter generally represents stronger phonon anharmonicity and therefore stronger phonon scattering, whereas smaller values indicate comparatively harmonic lattice vibrations. The acoustic Grüneisen parameter ($\gamma$) can be estimated from Poisson’s ratio using the following relation [68]

$$\gamma = \frac{3(1+\nu)}{2(2-3\nu)}, \tag{5}$$

$$A(\gamma) = \frac{5.720 \times 10^7 \times 0.849}{2 \times (1 - \frac{0.514}{\gamma} + \frac{0.228}{\gamma^2})}, \tag{6}$$

The coefficient $A(\gamma)$ appearing in the Slack expression is evaluated from the formalism described in Refs. [67,68].

Using these expressions, the lattice thermal conductivity at room temperature ($K_{ph}$) and the corresponding Grüneisen parameters are calculated, and the obtained values are summarized in

**Table 3**. The Grüneisen parameters of the three compounds imply medium level lattice anharmonicity.

In addition to the lattice thermal conductivity, the minimum thermal conductivity ($K_{min}$) is another important quantity for describing the lower limit of heat transport in a crystalline material. At sufficiently high temperatures, the phonon mean free path becomes strongly restricted by intense scattering and may approach dimensions comparable to interatomic distances. Under such conditions, heat transport reaches a limiting regime in which additional phonon scattering produces only a small further reduction in thermal conductivity. Therefore, minimum thermal conductivity provides a useful theoretical estimate of the lowest thermal conductivity that may be expected from the material [68,69]. In this limiting regime, contributions from individual crystal imperfections become less dominant compared with the intrinsic limitation imposed on phonon propagation. Based on the high-temperature Debye approach, Clarke proposed the following relation for estimating the minimum thermal conductivity [69]:

$$K_{min} = k_B v_m \, (V_{atomic})^{-2/3}, \tag{7}$$

where $k_B$ is the Boltzmann constant, $v_m$ denotes the average sound velocity, and $V_{atomic}$ represents the average volume occupied by one atom in the crystal. The calculated values of Debye temperature, Grüneisen parameter, $K_{min}$, and $K_{ph}$ are presented together in **Table 3**. These parameters collectively provide valuable insight into the lattice stiffness, anharmonicity, thermal stability, and heat-transport characteristics of the investigated Kagome compounds.

**Table 3** Calculated thermophysical parameters of $\beta Pd_5$ ($\beta$ = Ca, Sr, Ba), including Debye temperature, melting temperature, Grüneisen parameter, lattice thermal conductivity at 300 K, and minimum thermal conductivity.

| Compound | $\Theta_D$ (K) | $T_m$ (K) | $K_{min}$ ($Wm^{-1}K^{-1}$) | $K_{ph}$ ($Wm^{-1}K^{-1}$) | $\gamma$ |
| --- | --- | --- | --- | --- | --- |
| **$BaPd_5$** | 256.82 | 1247.452 | 0.442 | 4.317 | 1.908 |
| **$CaPd_5$** | 307.69 | 1485.186 | 0.544 | 6.911 | 1.812 |
| **$SrPd_5$** | 285.85 | 1377.387 | 0.500 | 5.990 | 1.823 |

It is interesting to note that the minimum lattice thermal conductivity of all the compounds under investigation are quite low comparable to some proposed systems suitable for thermal barrier coating applications [70,71].

# 4 Conclusions

In this study, the structural, mechanical, electronic, optical, vibrational, thermophysical, and radiation-shielding properties of the Pd-based Kagome compounds $\beta Pd_5$ ($\beta$ = Ca, Sr, Ba) were investigated using first-principles calculations. All three compounds were found to be mechanically and dynamically stable. Their band structures and density of states clearly show metallic behavior, mainly due to the strong contribution of Pd-d states near the Fermi level. Several important Kagome-related features, such as flat bands, van Hove singularities, Dirac-like crossings, and multiband Fermi surfaces, were observed. The inclusion of spin-orbit coupling causes small changes in the band positions and splitting, but the metallic nature of the compounds remains unchanged.

The optical results show that these compounds have strong interaction with electromagnetic radiation over a wide energy range. High reflectivity at low photon energy, broad absorption, noticeable optical conductivity, and strong plasmon peaks were obtained for all three systems. The radiation-shielding results further show that $BaPd_5$ performs better than $CaPd_5$ and $SrPd_5$ because of its higher attenuation ability and lower HVL and MFP values. The phonon and thermophysical results also indicate a gradual softening of the lattice from $CaPd_5$ to $BaPd_5$, which is reflected in the decreasing Debye temperature. The limiting phonon thermal conductivity of all three compounds are quite small. Most of the results presented herein are ovel and can be used as reference for further theoretical and experimental studies. Overall, the results suggest that $\beta Pd_5$ compounds are interesting multifunctional Kagome systems with possible applications in electronic, optical, thermal, and radiation-related fields.

## Acknowledgements

S.H.N. acknowledges the research grant (1151/5/52/RU/Science-07/19-20) from the Faculty of Science, University of Rajshahi, Bangladesh, which partly supported this work.

## Credit author statement

**Tanvir Khan** & **J. H. Abir:** Conceptualization, Investigation, Data curation, Methodology, Software, Writing- Original draft. **Md Rabi Us Sani Shapon:** Formal analysis, Writing- Reviewing and Editing **Razia Marzia**: Formal analysis, Writing- Reviewing and Editing, **S. H. Naqib**: Supervision, Validation, Formal analysis, Writing- Reviewing and Editing.

## Data availability statement

The data sets generated and/or analyzed in this study are available from the corresponding author upon reasonable request.

## Conflict of interest statement

The authors declare no competing interests.

## Declaration of Generative AI and AI-assisted technologies in the writing process

During the preparation of this work, the authors used ChatGPT (OpenAI) in order to improve the language, grammar, readability, and organization of the manuscript. After using this tool, the authors reviewed and edited the content as needed and take full responsibility for the content of the published article.

## References

[1] I. Syôzi, Statistics of kagomé lattice, Prog. Theor. Phys, 6 (1951) 306–308. https://doi.org/10.1143/ptp/6.3.306.

[2] T. Neupert, M.M. Denner, J.-X. Yin, R. Thomale, M.Z. Hasan, Charge order and superconductivity in Kagome materials, Nat. Phys, 18 (2022) 137–143. https://doi.org/10.1038/s41567-021-01404-y.

[3] J.-X. Yin, B. Lian, M.Z. Hasan, Topological Kagome magnets and superconductors, Nature, 612 (2022) 647–657. https://doi.org/10.1038/s41586-022-05516-0.

[4] S.K. Pradhan, Endless Dirac nodal lines and high mobility in Kagome semimetal $Ni_3In_2Se_2$: A theoretical and experimental study, J. Phys.: Condens. Matter, 36 (2024) 445601. https://doi.org/10.1088/1361-648X/ad6829.

[5] H. Ma, Angle-resolved photoemission study of V-based Kagome metal $CsV_8Sb_{12}$, Phys. Rev. B, 108 (2023) 235129. https://doi.org/10.1103/PhysRevB.108.235129.

[6] Y.-X. Jiang, Unconventional chiral charge order in Kagome superconductor $KV_3Sb_5$, Nat. Mater, 20 (2021) 1353–1357. https://doi.org/10.1038/s41563-021-01034-y.

[7] L. Ye, Massive Dirac fermions in a ferromagnetic Kagome metal, Nature, 555 (2018) 638–642. https://doi.org/10.1038/nature25987.

[8] W.R. Meier, J. Yan, M.A. McGuire, X.P. Wang, A.D. Christianson, B.C. Sales, Reorientation of antiferromagnetism in cobalt-doped FeSn, Phys. Rev. B, 100 (2019) 184421. https://doi.org/10.1103/PhysRevB.100.184421.

[9] W.R. Meier, Flat bands in the CoSn-type compounds, Phys. Rev. B, 102 (2020) 075148. https://doi.org/10.1103/PhysRevB.102.075148.

[10] Mst. Irin Naher, A. F. M. Yusuf Haider, Dholon Kumar Paul, M. L. Rahman, Firoze H. Haque, S. H. Naqib, First-principles investigation of the pressure dependent physical properties of intermetallic kagome $ZrRe_2$, Sci Rep (2026). https://doi.org/10.1038/s41598-026-73976-9.

[11] H. Huang, Flat-band-induced anomalous anisotropic charge transport and orbital magnetism in Kagome metal CoSn, Phys. Rev. Lett, 128 (2022) 096601. https://doi.org/10.1103/PhysRevLett.128.096601.

[12] M.I. Naher, M.A. Ali, M.M. Hossain, M.M. Uddin, S.H. Naqib, A comprehensive ab-initio insights into the pressure dependent mechanical, phonon, bonding, electronic, optical, and thermal properties of $CsV_3Sb_5$ Kagome compound, Results in Physics, 51 (2023) 106742. https://doi.org/10.1016/j.rinp.2023.106742.

[13] L. Yang, Theoretical prediction of superconductivity in boron Kagome monolayer: $MB_3$ (M = Be, Ca, Sr) and hydrogenated $CaB_3$, Chin. Phys. Lett, 40 (2023) 017402. https://doi.org/10.1088/0256-307X/40/1/017402.

[14] Z.Y. Qu, F.J.J. Han, T. Yu, M.L. Xu, Y.W. Li, G.C. Yang, Boron Kagome-layer-induced intrinsic superconductivity in a $MnB_3$ monolayer with a high critical temperature, Phys. Rev. B, 102 (2020) 075431. https://doi.org/10.1103/PhysRevB.102.075431.

[15] S.Y. Xie, A novel two-dimensional $MgB_6$ crystal: Metal-layer-stabilized boron Kagome lattice, Phys. Chem. Chem. Phys, 17 (2015) 1093–1098. https://doi.org/10.1039/C4CP03728F.

[16] T. Bo, P.F. Liu, L. Yan, B.T. Wang, Electron–phonon-coupling superconductivity in two-dimensional orthorhombic $MB_6$ (M = Mg, Ca, Ti, Y) and hexagonal $MB_6$ (M = Mg, Ca, Sc, Ti), Phys. Rev. Mater, 4 (2020) 114802. https://doi.org/10.1103/PhysRevMaterials.4.114802.

[17] A. Zelenskiy, T.L. Monchesky, M.L. Plumer, B.W. Southern, Anisotropic magnetic interactions in hexagonal AB-stacked Kagome lattice structures: Application to $Mn_3X$ (X = Ge, Sn, Ga) compounds, Phys. Rev. B, 103 (2021) 144401. https://doi.org/10.1103/PhysRevB.103.144401.

[18] D.Y. Zhang, Z.P. Hou, W.B. Mi, Progress in magnetic alloys with Kagome structure: Materials, fabrications, and physical properties, J. Mater. Chem. C, 10 (2022) 7748–7770. https://doi.org/10.1039/D2TC01190E.

[19] B. Mortazavi, X.Y. Zhuang, T. Rabczuk, A first-principles study on the physical properties of two-dimensional $Nb_3Cl_8$, $Nb_3Br_8$, and $Nb_3I_8$, Appl. Phys. A, 128 (2022) 934. https://doi.org/10.1007/s00339-022-06011-z.

[20] Y.L. Feng, Q. Yang, Enabling triferroics coupling in breathing Kagome lattice $Nb_3X_8$ (X = Cl, Br, I) monolayers, J. Mater. Chem. C, 11 (2023) 5762–5769. https://doi.org/10.1039/D3TC00560G.

[21] B.R. Ortiz, New Kagome prototype materials: Discovery of $KV_3Sb_5$, $RbV_3Sb_5$, and $CsV_3Sb_5$, Phys. Rev. Mater, 3 (2019) 094407. https://doi.org/10.1103/PhysRevMaterials.3.094407.

[22] Y.H. Gu, Y. Zhang, X.L. Feng, K. Jiang, J.P. Hu, Gapless excitations inside the fully gapped Kagome superconductors $AV_3Sb_5$, Phys. Rev. B, 105 (2022) L100502. https://doi.org/10.1103/PhysRevB.105.L100502.

[23] J.G. Si, W.J. Lu, Y.P. Sun, P.F. Liu, B.T. Wang, Charge-density wave and pressure-dependent superconductivity in the Kagome metal $CsV_3Sb_5$: A first-principles study, Phys. Rev. B, 105 (2022) 024517. https://doi.org/10.1103/PhysRevB.105.024517.

[24] S.W. Kim, H. Oh, E. Moon, Y. Kim, Monolayer Kagome metals $AV_3Sb_5$, Nat. Commun, 14 (2023) 591. https://doi.org/10.1038/s41467-023-36341-2.

[25] S.D. Wilson, B.R. Ortiz, $AV_3Sb_5$ Kagome superconductors, Nat. Rev. Mater, 9 (2024) 420–432. https://doi.org/10.1038/s41578-024-00677-y.

[26] B.R. Ortiz, Superconductivity in the $Z_2$ Kagome metal $KV_3Sb_5$, Phys. Rev. Mater, 5 (2021) 034801. https://doi.org/10.1103/PhysRevMaterials.5.034801.

[27] B.R. Ortiz, $CsV_3Sb_5$: A $Z_2$ topological Kagome metal with a superconducting ground state, Phys. Rev. Lett, 125 (2020) 247002. https://doi.org/10.1103/PhysRevLett.125.247002.

[28] L.T. Shi, J.G. Si, A. Liang, R. Turnbull, P.F. Liu, B.T. Wang, Topological and superconducting properties in bilayer Kagome metals $YT_6Sn_6$ (T = V, Nb, Ta), Phys. Rev. B, 107 (2023) 184503. https://doi.org/10.1103/PhysRevB.107.184503.

[29] M.Z. Shi, A new class of bilayer Kagome lattice compounds with Dirac nodal lines and pressure-induced superconductivity, Nat. Commun, 13 (2022) 2773. https://doi.org/10.1038/s41467-022-30442-0.

[30] Y. Yang, R. Wang, M.Z. Shi, Z. Wang, Z. Xiang, X.H. Chen, Type-II nodal-line fermions in the $Z_2$ topological semimetals $AV_6Sb_6$ (A = K, Rb, and Cs) with a Kagome bilayer, Phys. Rev. B, 104 (2021) 245128. https://doi.org/10.1103/PhysRevB.104.245128.

[31] D.F. Liu, Magnetic Weyl semimetal phase in a kagomé crystal, Science, 365 (2019) 1282–1285. https://doi.org/10.1126/science.aav2873.

[32] G. Sala, J.Y.Y. Lin, A.M. Samarakoon, D.S. Parker, A.F. May, M.B. Stone, Ferrimagnetic spin waves in honeycomb and triangular layers of $Mn_3Si_2Te_6$, Phys. Rev. B, 105 (2022) 214405. https://doi.org/10.1103/PhysRevB.105.214405.

[33] D. Huang, Probing the interlayer coupling in $2H\text{-}NbS_2$ via soft X-ray angle-resolved photoemission spectroscopy, Phys. Rev. B, 105 (2022) 245145. https://doi.org/10.1103/PhysRevB.105.245145.

[34] C. Mielke, Local spectroscopic evidence for a nodeless magnetic Kagome superconductor $CeRu_2$, J. Phys.: Condens. Matter, 34 (2022) 485601. https://doi.org/10.1088/1361-648X/ac9813.

[35] M. Pereiro, D. Yudin, J. Chico, C. Etz, O. Eriksson, A. Bergman, Topological excitations in a Kagome magnet, Nat. Commun, 5 (2014) 4815. https://doi.org/10.1038/ncomms5815.

[36] S. Shao, Intertwining of magnetism and charge ordering in Kagome FeGe, ACS Nano, 17 (2023) 10164–10171. https://doi.org/10.1021/acsnano.3c00229.

[37] S. Xiao, D. Zhang, N. Wang, Giant anomalous Hall and Nernst conductivities in cubic $Fe_3Pt$ and $Ni_3In$, J. Phys. D: Appl. Phys, 56 (2023) 454001. https://doi.org/10.1088/1361-6463/acea2d.

[38] B.H. Zhang, J.Y. Ji, C.S. Xu, H.J. Xiang, Electronic and magnetic origins of unconventional charge-density wave in Kagome FeGe, Phys. Rev. B, 110 (2024) 125139. https://doi.org/10.1103/PhysRevB.110.125139.

[39] S.S. Philip, J. Yang, D. Louca, P.F.S. Rosa, J.D. Thompson, K.L. Page, Bismuth Kagome sublattice distortions by quenching and flux pinning in superconducting $RbBi_2$, Phys. Rev. B, 104 (2021) 104503. https://doi.org/10.1103/PhysRevB.104.104503.

[40] W. Qin, B. Xu, S. Liao, G. Liu, B. Sun, M. Wu, Flat-band splitting-induced tunable magnetism in defective $CrI_3$ monolayer, Solid State Commun, 321 (2020) 114037. https://doi.org/10.1016/j.ssc.2020.114037.

[41] X.R. Li, Y. Dai, Y.D. Ma, Q.L. Sun, W. Wei, B.B. Huang, Exotic quantum spin Hall effect and anisotropic spin splitting in carbon-based $TMC_6$ (TM = Mo, W) Kagome monolayers, Carbon, 109 (2016) 788–794. https://doi.org/10.1016/j.carbon.2016.08.089.

[42] H.J. Kim, M.J. Kim, J. Lee, J.M. Ok, C.-J. Kang, Tuning the flat band with in-plane biaxial strain and the emergence of superconductivity in $Ni_3Sn$, Phys. Rev. B, 110 (2024) 024504. https://doi.org/10.1103/PhysRevB.110.024504.

[43] J. Ye, Z. Huang, X. Wu, J.-M. Zhang, Topological electron and phonon flat bands in novel Kagome superconductor $XPd_5$ (X = Ca, Sr, Ba), npj Comput. Mater, 11 (2025) 331. https://doi.org/10.1038/s41524-025-01815-y.

[44] S. Baidya, A.V. Mallik, S. Bhattacharjee, T. Saha-Dasgupta, Interplay of magnetism and topological superconductivity in bilayer Kagome metals, Phys. Rev. Lett, 125 (2020) 026401. https://doi.org/10.1103/PhysRevLett.125.026401.

[45] J.T. Yang, C. Jing, Y.C. Xiong, S.J. Luo, Electronic structures and magnetic properties of two-dimensional honeycomb-Kagome-structured $V_2O_3$ monolayer and $V_2O_3/M(0001)$ (M = Zr and Hf) system, J. Magn. Magn. Mater, 564 (2022) 170161. https://doi.org/10.1016/j.jmmm.2022.170161.

[46] Y.C. Zhao, M.X. Zhu, Y. Wang, P. Li, Honeycomb-Kagome lattice $Na_3Te_2$: Dirac half-metal with quantum anomalous Hall effect, Chem. Phys, 562 (2022) 111658. https://doi.org/10.1016/j.chemphys.2022.111658.

[47] J.G. Si, Coexistence of superconductivity and topological phase in Kagome metals $ANb_3Bi_5$ (A = K, Rb, Cs), npj Comput. Mater, 10 (2024) 96. https://doi.org/10.1038/s41524-024-01291-w.

[48] S.T. Peng, Realizing Kagome band structure in two-dimensional Kagome surface states of $RV_6Sn_6$ (R = Gd, Ho), Phys. Rev. Lett, 127 (2021) 266401. https://doi.org/10.1103/PhysRevLett.127.266401.

[49] W. Khan, Theoretical and experimental study on the optoelectronic properties of $Nb_3O_7(OH)$ and $Nb_2O_5$ photoelectrodes, J. Phys. Chem. C, 120 (2016) 23329–23338. https://doi.org/10.1021/acs.jpcc.6b06391.

[50] M.I. Naher, S.H. Naqib, A comprehensive study of the thermophysical and optoelectronic properties of $Nb_2P_5$ via ab-initio technique, Results in Physics, 28 (2021) 104623. https://doi.org/10.1016/j.rinp.2021.104623.

[51] H.O. Tekin, G. AlMisned, S.A. Issa, H.M. Zakaly, A rapid and direct method for half value layer calculations for nuclear safety studies using MCNPX Monte Carlo code, Nucl. Eng. Technol, 54 (2022) 3317–3323. https://doi.org/10.1016/j.net.2022.03.037.

[52] K. Momma, F. Izumi, VESTA 3 for three-dimensional visualization of crystal, volumetric and morphology data, J. Appl. Crystallogr, 44 (2011) 1272–1276. https://doi.org/10.1107/S0021889811038970.

[53] G. Kresse, J. Furthmüller, Efficient iterative schemes for ab initio total-energy calculations using a plane-wave basis set, Phys. Rev. B, 54 (1996) 11169–11186. https://doi.org/10.1103/PhysRevB.54.11169.

[54] G. Kresse, D. Joubert, From ultrasoft pseudopotentials to the projector augmented-wave method, Phys. Rev. B, 59 (1999) 1758–1775. https://doi.org/10.1103/PhysRevB.59.1758.

[55] J.P. Perdew, K. Burke, M. Ernzerhof, Generalized gradient approximation made simple, Phys. Rev. Lett, 77 (1996) 3865–3868. https://doi.org/10.1103/PhysRevLett.77.3865.

[56] P. Giannozzi, Quantum ESPRESSO: a modular and open-source software project for quantum simulations of materials, J. Phys. Condens. Matter, 21 (2009) 395502. https://doi.org/10.1088/0953-8984/21/39/395502.

[57] D.R. Hamann, Optimized norm-conserving Vanderbilt pseudopotentials, Phys. Rev. B, 88 (2013) 085117. https://doi.org/10.1103/PhysRevB.88.085117.

[58] E. Şakar, Ö.F. Özpolat, B. Alım, M.I. Sayyed, M. Kurudirek, Phy-X/PSD: Development of a user-friendly online software for calculation of parameters relevant to radiation shielding and dosimetry, Radiat. Phys. Chem, 166 (2019) 108496. https://doi.org/10.1016/j.radphyschem.2019.108496.

[59] F. Mouhat, F.-X. Coudert, Necessary and sufficient elastic stability conditions in various crystal systems, Physical Review B, 90 (2014) 224104. https://doi.org/10.1103/PhysRevB.90.224104.

[60] M. Born, K. Huang, Dynamical Theory of Crystal Lattices. Oxford, U.K.: Oxford Univ. Press, 1996. https://doi.org/10.1093/oso/9780192670083.001.0001.

[61] R. Ahmed, M. Mahamudujjaman, M.A. Afzal, M.S. Islam, R.S. Islam, S.H. Naqib, DFT based comparative analysis of the physical properties of some binary transition metal carbides XC (X = Nb, Ta, Ti), Journal of Materials Research and Technology, 24 (2023) 4808-4832. 10.1016/j.jmrt.2023.04.147.

[62] Y. Hu, Tunable topological Dirac surface states and van Hove singularities in Kagome metal $GdV_6Sn_6$, Sci. Adv, 8 (2022) eadd2024. https://doi.org/10.1126/sciadv.add2024.

[63] T. Khan, F. Parvin, S.H. Naqib, Ab-Initio Study of Structural, Magnetic, Optoelectronic and Thermophysical Properties of Heusler Compound HoPdBi, Adv. Phys. Res, 5 (2026) e70172. https://doi.org/10.1002/apxr.70172.

[64] M.I. Naher, S.H. Naqib, First-principles insights into the mechanical, optoelectronic, thermophysical, and lattice dynamical properties of binary topological semimetal $BaGa_2$, Results Phys, 37 (2022) 105507. https://doi.org/10.1016/j.rinp.2022.105507.

[65] O.L. Anderson, A simplified method for calculating the Debye temperature from elastic constants, J. Phys. Chem. Solids, 24 (1963) 909–917. https://doi.org/10.1016/0022-3697(63)90067-2.

[66] T. Rahman, Pressure dependent topological, superconducting, optoelectronic and thermophysical properties of $Ta_2Se$ chalcogenide: Theoretical insights, Next Materials, 13 (2026) 102863. https://doi.org/10.1016/j.nxmate.2026.102863.

[67] G.A. Slack, The thermal conductivity of nonmetallic crystals, in Solid State Physics, vol. 34, New York, NY, USA: Academic Press, 1947, pp. 1–71. https://doi.org/10.1016/S0081-1947(08)60359-8.

[68] C.L. Julian, Theory of heat conduction in rare-gas crystals, Phys. Rev, 137 (1965) A128–A137. https://doi.org/10.1103/PhysRev.137.A128.

[69] D.G. Cahill, S.K. Watson, R.O. Pohl, Lower limit to the thermal conductivity of disordered crystals, Phys. Rev. B, 46 (1992) 6131–6140. https://doi.org/10.1103/PhysRevB.46.6131.

[70] A. Hossain, M.M. Hossain, H. Akter, M.M. Uddin, M.A. Ali, S.H. Naqib, Ultralow lattice thermal conductivity with outstanding figure of merit of predicted Zintl phases: $XIn_2C_2$ (X = Sr, Ba), ACS Appl. Energy Mater., 8 (2025) 5092 - 5109. https://doi.org/10.1021/acsaem.4c03329.

[71] S. Islam, M.R. Rana, Prima Das, K. Hoque, S.H. Naqib, M.A. Ali, DFT insights into i-MAB phase, $Mo_4Y_2Al_3B_6$: a potential thermal barrier coating and solar heat reducing material, Phys. Scr., 99 (2024) 055975. DOI 10.1088/1402-4896/ad3d90.